\documentclass[peerreview]{article}
\DeclareUnicodeCharacter{200B}{\hspace{0pt}}
\usepackage[utf8]{inputenc}
\usepackage{amsmath}
\usepackage{amssymb}
\usepackage{commath}
\usepackage{multirow}
\usepackage{algorithmicx}
\usepackage{algpseudocode}
\usepackage{mdframed}
\usepackage{algpseudocode}
\usepackage{needspace}
\usepackage{comment}
\usepackage{subcaption}
\usepackage{float}
\usepackage{graphicx}
\usepackage{xcolor}
\usepackage[caption = false]{subfig}
\usepackage[english]{babel}
\usepackage[utf8]{inputenc}
\usepackage{adjustbox}
\usepackage{url}
\usepackage{outlines}
\usepackage{mdframed}
\usepackage{authblk}
\usepackage{titling}
\usepackage{ltablex}      
\usepackage{booktabs}     
\keepXColumns              

\usepackage{longtable}
\usepackage{rotating}
\usepackage{adjustbox}
\usepackage{geometry}
\usepackage{placeins}
\usepackage{siunitx}           
\usepackage{caption}
\usepackage{makecell}

\keepXColumns 

\usepackage[nottoc]{tocbibind}

\usepackage[style=ieee, backend=biber]{biblatex} 
\title{A Data-Efficient Physics-Informed Reduced Order Thermal Model for an Electronic Control Unit of an Electromechanical Brake System}
\author{
	Neelakantan Padmanabhan \\ \texttt{neel.padmanabhan@zf.com}
	\and
	John Neely \\ \texttt{john.neely@zf.com}
}
\date{\today}

\begin{document}
	\maketitle
	\begin{abstract}
	A physics-informed reduced-order thermal model (ROM) for the electronic control unit (ECU) of an electromechanical braking (EMB) system is developed. The model predicts the case temperatures of the inverter MOSFETs as well as the surface temperatures of the printed circuit board assembly (PCBA). The proposed ROM is based on the Lumped Parameter Linear Superposition (LPLSP) methodology. Previous implementations of the LPLSP framework were primarily developed for simulation-based systems exhibiting linear or piecewise-linear behavior. In contrast, the present work extends the methodology to experimentally measured systems in which both the inputs and outputs are affected by inherent nonlinearities, including sensor noise, switching-induced power fluctuations, motor dithering, and other operational effects. A physics-informed power dissipation model and a single-shot parameter estimation framework are introduced to enable direct model development from transient experimental measurements. The resulting ROM predicts temperatures with mean absolute percentages errors below 6.1 \% of measured test data across a wide range of operating conditions. The time required for model development is on the order of $O(10^1)$ s, while temperature prediction for previously unseen operating profiles requires only $O(10^0)$ s. The proposed approach provides a computationally efficient and accurate thermal modeling framework for experimentally measured systems and is well suited for reliability assessment, durability studies, life-cycle analysis, and accelerated product development. 
	\end{abstract}
	\section{Introduction}
	Thermal management is a critical aspect of automotive electronic control units (ECUs), particularly in safety-critical applications such as braking systems. Excessive operating temperatures and thermal cycling can adversely affect the reliability, performance, and life of components. Accurate prediction of component temperatures over a wide range of operating conditions is therefore essential during product development, validation, and durability assessment. \\
	Such studies are commonly performed using either simulation models or experimental test setups. Simulation-based approaches are particularly valuable during early design stages of product development because they enable thermal performance to be evaluated even before a physical prototype is available. However, the accuracy of simulations is ultimately limited by the fidelity of the underlying assumptions, governing equations of the system, material properties, boundary conditions, and model simplifications. Additionally, simulations may not fully capture the nonlinearities and sources of variability present in physical systems. Further, the time required to build, and run detailed thermal simulations can range from several hours to days or even months for highly complex systems. Once a prototype becomes available, experimental testing is often the preferred approach for reliability studies, life-cycle assessment and final design validation because it provides direct measurements of response of the actual system. However, experimental testing can be expensive and time-consuming, especially when a large number of operating conditions must be investigated. Individual experiments often require stabilization and cooldown periods between test cases, resulting in tests lasting from several days to months. Additional challenges arise when tests must be performed in specialized environmental conditions such as testing in a thermal chamber, which introduces additional complexity, cost, and scheduling constraints. Thus, a computationally efficient and accurate reduced order model (ROM) of an experimental test setup is of great interest because it can substantially reduce the number of experiments required during design validation, reliability assessment, development of Highly Accelerated Life Testing (HALT) and High Accelerated Stress Testing (HAST) models. \\
	Reduced-order models (ROMs) have been widely adopted to reduce the computational cost associated with high-fidelity thermal simulations while preserving the dominant thermal dynamics of the underlying system. A variety of ROM methodologies have been studied and implemented in the literature. Compact Thermal Networks (CTNs) including Foster and Cauer Thermal Networks \cite{CTN1,CTN2,CTN3} represent thermal systems using an RC ladder network topology which can exactly represent 1D heat diffusion and are computationally efficient. However, their accuracy depends strongly on the quality of the constructed thermal network and parameter extraction, especially for complex thermal systems. In addition, the mathematical transformations used during network reduction can cause individual RC elements to lose a direct physical correspondence with the underlying geometry. Projection-based approaches such as Krylov subspace and Proper Orthogonal Decomposition \cite{krylov1,krylov2,krylov3,krylov4,BT1,POD1,POD2,POD3,POD4}, reduce the dimensionality of large thermal models, while retaining the dominant behavior of the original system. These methods have shown excellent speed ups in computation but they require a high fidelity model as a starting point and their accuracy is generally highest within the operating conditions represented during the model generation stage and can degrade when extrapolated beyond the training space. Physics-Data hybrid model such as PINN (Physics Informed Neural Networks) \cite{PINN1,PINN2,PINN3,PINN4} combine data from simulations or measurements with governing physical equations to construct surrogate representations that can create accurate ROMs, but they often require diverse training data, careful hyperparameter tuning, and significant training effort for the model to generalize for highly non-linear systems and may show reduced extrapolation capabilities outside the training domain. Lumped Parameter Thermal Networks \cite{LPTN1,LPTN2} also use an electrical circuit analogy similar to CTNs, however they are generally easier to interpret physically as they break down the system into discrete nodes with physical properties and the nodes can be arranged in any arbitrary topology to match the physical geometry of the device. However, development of accurate LPTNs requires knowledge of thermal pathways, careful calibration of thermal parameters, and the resulting network can have low spatial resolution for highly complex systems, which can reduce model fidelity. Single‑shot system identification methods such as operator inference \cite{OPIN1, OPIN2, OPIN3}, weak‑form estimators \cite{WFest}, classical system identification \cite{ClassicID1,ClassicID2} approaches enable direct estimation of ROM from transient datasets without repeated model evaluation. These methods are highly computationally efficient, but their accuracy is highly dependent on the training data and they generally provide less physical interpretability compared to physics based thermal network models. Further, linear superposition based thermal models have also been used for transient thermal analysis because they combine the physical interpretability of lumped thermal networks with the computational efficiency of reduced order models. The Lumped Parameter Linear Superposition (LPLSP) framework \cite{IEEE_neel,SAE1_neel,SAE2_neel} builds on ideas from CTNs, LPTNs and projection based methods and combines them with single shot parameter estimation techniques to develop compact thermal model. In our previous work, the methodology was successfully applied to simulation based thermal systems and was able to accurately predict temperatures using only a short burst of transient simulation data. This resulted in a highly accurate ROM that required substantially low data for model development compared to conventional data driven model development methods. While this demonstrated the effectiveness of the approach, the thermal inputs in those studies were known exactly and could be prescribed directly during model development. Physical test systems present an additional challenge because the heat generated within the system cannot be measured directly and must instead be inferred from experimentally measured quantities. Consequently, the applicability of the LPLSP methodology to experimentally measured systems remains relatively unexplored. Several of the aforementioned methods have been applied to test systems including development of digital twins, ROM for electronics cooling, thermal energy storage systems, microfluidic devices, and spacecraft thermal analysis \cite{ROM_exp1,ROM_exp2,ROM_exp3,ROM_exp4,ROM_exp5,ROM_exp6}. However, the majority of these studies use simulation derived data as the basis for model development. Experimental test systems introduce several challenges that are often not present or significantly simplified in simulation environments, including sensor noise, switching-induced power fluctuations, actuator position dithering, component variability, and test-to-test uncertainty. As a result, methodologies developed and validated using simulation derived datasets may not directly translate to experimentally measured systems. The present work addresses this challenge by extending the LPLSP framework to a physical electromechanical brake (EMB) electronic control unit using transient experimental measurements while retaining physical interpretability and requiring only a limited amount of training data. \\
	The contributions of this work are twofold. First, a physics-informed ROM is developed directly from transient measurements obtained from a physical EMB test setup, enabling rapid thermal prediction while reducing the need for extensive experimental test runs. Second, the methodology is demonstrated on a system containing several practical nonlinearities, including switching-induced power fluctuations, sensor noise, and actuator position dithering, thereby extending the applicability of the LPLSP framework beyond the predominantly linear and simulation-based systems considered in previous studies. The remainder of this paper is organized as follows. Section \ref{section:exp} describes the experimental test setup and instrumentation. Section \ref{section:ROM} presents the LPLSP ROM framework, while Section \ref{section:ROMdev} describes the modifications introduced for experimental test systems and model development procedure. The validation results are presented in Section \ref{section:results}.
	\section{Experimental test setup} \label{section:exp}
\begin{figure}[!t]
		\centering
		\includegraphics[width=1\textwidth]{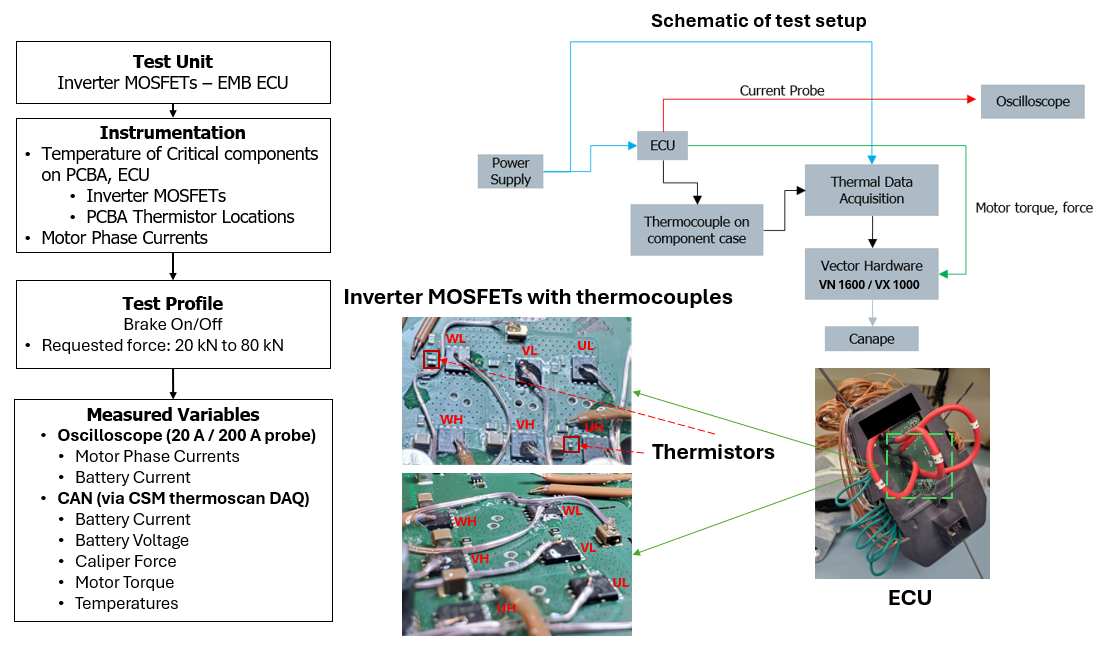}
		\caption{\normalsize Schematic of test setup - Inverter Module of electromechanical brake ECU instrumented with thermocouples}
		\label{fig:schematic}
	\end{figure}

	The experimental thermal system consists of an electromechanical brake (EMB) comprising a brake caliper actuated by a three-phase permanent magnet synchronous motor (PMSM) controlled by an electronic control unit (ECU). A rotary-to-linear actuation mechanism converts the motor torque into the braking force applied by the caliper. A battery supplies DC power to the system, which is converted into three-phase AC power by an inverter module within the ECU. The thermal system modeled in this work is the inverter module, specifically the inverter MOSFETs. The motor is driven by a three-phase inverter consisting of three half-bridge circuits, with each half bridge containing a high-side and a low-side MOSFET, resulting in a total of six MOSFETs. Each MOSFET package is instrumented with a thermocouple mounted on the top surface to measure its case temperature. In addition to the thermocouples, three thermistors are placed on the PCBA in close proximity to the inverter bridge. Thermistor 1 is located between phases 1 and 2, while Thermistors 2 and 3 are positioned adjacent to phase 3. A schematic of the test setup is shown in Fig. \ref{fig:schematic}. The thermocouple signals are acquired using a CSM data logger and are transmitted to CANape for data logging and visualization. The thermistor temperatures, requested brake force, motor torque, phase currents, duty cycles, battery current, and battery voltage are measured using custom software implemented on the ECU and are acquired through CANape via Vector hardware interfaces. \\	
	The control algorithm implemented in the ECU software takes the requested caliper force as an input and computes the motor torque required to achieve the desired braking force. The corresponding three-phase currents are then generated to drive the motor. During this process, heat is generated within the inverter MOSFETs that convert the DC power from battery into three-phase AC power. Heat generation in the MOSFETs primarily occurs due to conduction losses associated with current flow through the device and switching losses resulting from the rapid switching of the MOSFETs. Additional losses arise from charging and discharging the device parasitic capacitances during each PWM cycle, independent of the phase current and duty cycle. Among these mechanisms, conduction and switching losses constitute the dominant modes of heat generation. The power dissipation in the MOSFETs can be expressed as a function of the measured phase currents $(I_U, I_V, I_W)$, duty cycles $(D_U, D_V, D_W)$, battery voltage $(V_{DC})$, and switching frequency $(f_{sw})$. The exact form of the power dissipation model used in this work is presented in Section \ref{Section:Power}.
	\section{Lumped Parameter Linear Superposition (LPLSP) based reduced order model (ROM)} \label{section:ROM}
	The Lumped Parameter Linear Superposition (LPLSP) model combines the concepts of lumped thermal parameters and linear superposition for transient thermal analysis. In lumped thermal systems, the physical properties of the system, such as thermal conductivity, density, specific heat, geometry, and material volume, are combined to form equivalent thermal resistances and thermal capacitances, analogous to electrical resistances and capacitors in an electrical circuit. These lumped thermal parameters are obtained from the governing energy equations that describe the evolution of temperature in a thermal system as a function of its physical composition and external boundary conditions. \\	
	The thermal resistances and capacitances are subsequently combined using the principle of linear superposition to develop a compact representation of the transient temperature response at one or more locations within the thermal system subjected to multiple heat sources and sinks. The reader is referred to \cite{IEEE_neel,SAE1_neel,SAE2_neel} for a detailed derivation of the LPLSP model. For brevity, only the final form of the governing equation is presented here. The transient temperature response of a thermal system is expressed as,
	\begin{equation} 
	T_i(t) = T_0 + \sum_{j=1}^{N} P_j(t)\,R_{ij} \left(1-e^{-K_{ij}t}\right), 
	\label{eq:LPLSP} 
	\end{equation}
	where $T_0$​ is the initial temperature, $N$ is the number of heat sources, $P_j(t)$ is the power dissipation of heat source $j$, and $R_{ij}$​ and $K_{ij}$​ are the thermal resistance and time constant relating heat source $j$ to measurement location $i$, respectively. The original formulation required a number of simulations equal to the number of heat sources present in the system in order to estimate all the thermal parameters. While the resulting ROM substantially reduced the computational effort required for evaluating previously unseen operating conditions, the number of pilot simulations required for model development became prohibitively large for complex thermal systems. \\
	In our previous work, the LPLSP framework was extended by introducing an ensemble parameter estimation approach that simultaneously estimates all $R_{ij}$ and $K_{ij}$​ parameters for all measured temperatures $T_i$​ using a single transient simulation dataset. Using this approach, only a short-duration simulation with a transient input power profile, including pseudo-random excitation, was required for model development. Typical training durations were on the order of 10-15 s with $\Delta t=0.5 s$. The resulting models demonstrated temperature prediction errors within 3 \% of the corresponding high-fidelity simulation results. An implementation of this method can be found in the following repository \cite{neel_github}. While the previous formulation proved effective for simulation-based systems, the extension of the methodology to physical test setups introduces a fundamentally different challenge. The primary challenge in extending the LPLSP framework to experimental systems is not the estimation of the thermal network parameters themselves, but development of a physically meaningful representation of the underlying heat generation mechanisms. The LPLSP formulation performs exceptionally well for simulated systems because the reference conditions are well defined and the power dissipation associated with each heat source is known a priori. Furthermore, arbitrary transient excitation, including pseudo-random power dissipation profiles, can be prescribed to measure the temperature response, during model development. However, extending the methodology to physical test setups is considerably more challenging because the heat dissipated within the inverter MOSFETs cannot be measured directly and must instead be inferred from experimentally measurable quantities such as voltages, currents, duty cycles, and switching frequency. In addition, temperature measurements acquired from thermocouples and thermistors are inherently noisy and often exhibit multiple thermal time constants. Physical systems are also affected by nonlinearities that are absent or significantly simplified in simulations, including switching-induced power fluctuations, motor dithering, measurement uncertainty, and component variability. Hence, unlike simulation environments, pseudo-random power dissipation cannot be applied to a physical test setup. The true inputs to the system are the quantities that can be controlled or measured experimentally and the corresponding heat generation within the inverter must therefore be estimated from these measured quantities. Accurate monitoring of the system inputs and the resulting temperature response is critical for ROM development. A further challenge is the representation of power dissipation. A direct estimate of the net electrical power balance was initially considered,
	\begin{equation} 
	P_T = V_{\mathrm{batt}} [I_{\mathrm{batt}} - \left( I_U D_U + I_V D_V + I_W D_W \right)]. 
	\label{eq:PT} 
	\end{equation}
	Although this was dimensionally consistent, this quantity is not physically meaningful from a thermal modeling perspective because the thermal boundary associated with the dissipated power is not explicitly defined. In addition, direct use of $P_T$​ tends to increase the likelihood of overfitting, requires a larger amount of training data, and generally results in lower prediction accuracy when extrapolated beyond the training conditions. \\
	To address these challenges, the power dissipation in each MOSFET is parameterized using physically meaningful loss mechanisms,
	\begin{equation} 
		P(t)= \beta_1 I_{\mathrm{ph}}^2 D + \beta_2 \left|I_{\mathrm{ph}}\right| f_{\mathrm{sw}} D + \beta_3 f_{\mathrm{sw}},
	\label{eq:MOSFETPower}	
	\end{equation}
	where the first term represents conduction losses, the second term represents switching losses, and the third term represents losses associated with charging and discharging parasitic capacitances during each switching cycle. For ROM development, the measured signals, including battery voltage, phase currents, requested force, and motor torque, are recorded together with the temperatures of the MOSFETs and PCB surface. Using the measured electrical quantities, the parameterized power dissipation of the six inverter MOSFETs is computed as,
	\begin{equation} 
		\mathbf{P}(t)= \begin{bmatrix} P_1(t) \\ P_2(t) \\ P_3(t) \\ P_4(t) \\ P_5(t) \\ P_6(t) \end{bmatrix}. 
		\label{eq:PowerVector} 
	\end{equation}
	This input power vector is then propagated through the thermal network to determine the component temperatures, 
	\begin{equation} 
		T_i(t) = T_{i,\mathrm{bias}} + \sum_{j=1}^{N} P_j(t)\,R_{ij} \left(1-e^{-K_{ij}t}\right) \label{eq:LPLSP_bias}.
	\end{equation}
	Unlike the previous formulation, the initial temperature is not treated as a constant. Instead, a bias temperature, $T_{i,\mathrm{bias}}$​, is introduced and is obtained directly from the first element of the measured temperature time history. This modification allows the model to accommodate varying initial conditions commonly encountered in physical test setups.
	\section{ROM development process} \label{section:ROMdev}
	This section covers the process of data acquisition from the test setup, generation of input power dissipation for the model, parameter estimation for the model and temperature prediction from the model.
	\subsection{Data acquisition from the test setup and selection of training data}
\begin{figure}[htbp]
		\centering
		\includegraphics[width=0.6\linewidth]{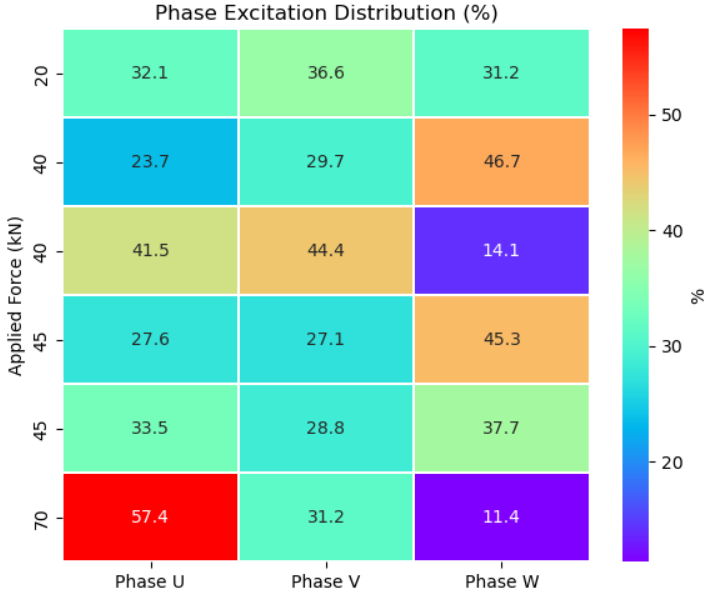}
		\caption{Comparison of phase excitation distribution for different applied forces}
		\label{fig:Phase}
	\end{figure}

	The first step in ROM development is the acquisition of experimental data from the EMB test setup. After the ECU is powered on, the system is allowed to run for approximately $20-30$ minutes while monitoring the temperatures of the MOSFETs and PCB surface. During this period, an initial rise in temperature is observed due to standby-mode power dissipation in the microcontroller and several other peripheral ICs that are powered when the ECU is turned on. Once the temperatures stabilize and a stationary condition is reached, acquisition of the training dataset is initiated. \\
	Initially, a training dataset where $45 kN$ of caliper force application, held for a duration of $15 s$ followed by a cooldown period of approximately $2$ minutes was used for model development. While the resulting model was able to predict temperatures accurately for some operating conditions, the predictions for previously unseen force requests were inconsistent across different force levels. For some force requests, the predictions were highly accurate, whereas for others the errors propagated systematically with time. At first, this behavior was attributed to a modeling error. Several attempts were made to improve the model structure by introducing multi-pole formulations with two to five sets of thermal parameters. However, these modifications did not result in any significant improvement in prediction accuracy. As a result, the temperature responses from both the thermocouples and thermistors were investigated across a range of applied forces. Two distinct observations were made during this investigation.
	\begin{itemize}
		\item \textbf{Motor position dependent phase heating:} The thermocouple temperatures, which represent the MOSFET case temperatures, varied significantly across different force levels. For example, if a $20 kN$ force request resulted in the high-side MOSFET of Phase W exhibiting the largest temperature rise compared to the MOSFETs on Phases U and V, applying a force of $40 kN$ did not necessarily increase this response proportionally. In several cases, the temperature of the high-side MOSFET on Phase W was actually lower than the temperatures observed on Phases U and V at higher force levels. A likely explanation for this behavior lies in the electromechanical characteristics of the braking system. The motor drives a piston through a rotary-to-linear actuation mechanism until the piston contacts the rotor via brake pads and generates the requested braking force. During the force hold portion of the profile, the motor settles at a particular electrical angle that may lie within any of the three phases. Depending on the final rotor position and the controller response, the current distribution among the motor phases can vary between tests, resulting in different MOSFET heating patterns. Consequently, if the motor settles near Phase W during a $20 kN$ force request, it does not necessarily settle near the same phase during a subsequent $40 kN$ force request. In addition, the motor experiences small-amplitude dithering caused by encoder resolution limits, electrical noise, controller dynamics and mechanical effects such as stiffness of caliper, brake pads and gearbox lash. As a result, following a force application, the motor does not necessarily return to the same initial position. Therefore, even two consecutive $20 kN$ force requests may result in different final motor angles and different phase-dependent current distributions. This can lead to variations in the measured thermocouple temperatures between experiments, and thermal parameters estimated using a single force level alone may result in inconsistent temperature predictions. 
		\item \textbf{Thermal paths:} The thermistor temperatures were observed to be considerably more consistent across different force levels. These temperatures represent PCB surface temperatures at close proximity to the MOSFETs but appear to be less sensitive to motor rotation or phase-locking effects, likely because of the thermal path between the inverter MOSFETs and the thermistors. As a result, the thermistor temperature responses scaled more consistently with force and current. For example, the temperature response at $80 kN$ was approximately proportional to the response observed at $40 kN$, and so on.
	\end{itemize}
	To estimate thermal model parameters that adequately represent phase-locking behavior across all three phases, several preliminary tests were performed using force increments of $20 kN$, together with additional tests using smaller force increments. The measured currents, duty cycles, and temperature responses were then analyzed to determine which phase dominated during the force-hold portion of the test.
	To accomplish this, trapezoidal integration was performed on the phase currents, estimated conduction-loss terms, and measured temperatures:
	\begin{equation} 
		A = \sum_{k=1}^{N-1} \frac{y_k+y_{k+1}}{2} \Delta t, \label{eq:trapz} 
	\end{equation} where $y_k$ represents the sampled signal. The quantities integrated include \begin{equation} I_{\mathrm{Area},i}=\int I_i(t)\,dt, \end{equation} 
	\begin{equation} P_{\mathrm{HS},i,\mathrm{Area}} = \int I_i^2(t)D_i(t)\,dt, \end{equation}
	\begin{equation} P_{\mathrm{LS},i,\mathrm{Area}} = \int I_i^2(t)\left[1-D_i(t)\right]dt, \end{equation} and 
	\begin{equation} T_{\mathrm{Area},j} = \int T_j(t)\,dt. \end{equation}
	The current and conduction-loss integrals indicate whether a particular phase is dominant during a force application, while the temperature integrals indicate whether the corresponding thermal response is consistent. Using this analysis, one dataset representative of each dominant phase was selected for ROM training. A summary of this is presented in Figure \ref{fig:Phase}. \\
	The final training dataset consisted of a $70 kN$ force application held for $30 s$ that exhibited dominance in Phase U, a $40 kN$ force application held for $30 s$ that exhibited dominance in Phase V, and a second $40 kN$ force application held for $30 s$ that exhibited dominance in Phase W. These three datasets were then used together for model development, allowing the algorithm to determine a set of thermal parameters that capture the effects of motor-position variability and phase-dependent power dissipation. All signals were acquired at a sampling interval of 1 ms. Ideally, a sampling interval of $100-200 \mu s$ would provide improved characterization of switching-related dynamics. However, the present study was limited by the available data acquisition hardware. The preferred training profile consists of a force application held for at least $15-20 s$ followed by a cooldown period of approximately $2$ minutes. This type of profile allows the optimizer to observe both heating and cooling behavior while capturing slow and fast dynamics in the inputs and outputs. Once the model parameters have been estimated, temperature prediction from the ROM can be evaluated using a variety of operating profiles, including rapid repeated force applications, medium-duration events, long-duration steady-state loads, or any combination thereof. No filtering was applied to either the measured currents or measured temperatures prior to model development. The data were organized as time histories of phase currents, duty cycles, MOSFET temperatures, and thermistor temperatures.
	\subsection{Physics informed surrogate power dissipation} \label{Section:Power}
	The ROM input power dissipation model was developed and refined through multiple stages. The initial approach utilized the rank-reduced parameter estimation methodology developed in our previous work \cite{SAE2_neel}. While this approach performed well with simulation data, as discussed previously, its application to experimental measurements proved more challenging. The primary challenge was the representation of inverter power dissipation. Conduction losses in a MOSFET are commonly expressed as,
	\begin{equation}
		P_{cond} = I^2 _{RMS} R_{\mathrm{DS(on)}},
	\end{equation}
	while switching losses are commonly expressed as,
	\begin{equation}
	P_{sw} = \frac{1}{2} V_{DS} I_D (t_r + t_f) f_{sw},
	\end{equation}
	where $R_{\mathrm{DS(on)}}$, $t_r$ and $t_f$ are device specific parameters. However, these parameters are themselves functions of operating conditions, particularly temperature. To make the power dissipation formulation more general, a parameterized representation of the total power dissipation is adopted in this work. In addition to the variability of these parameters, it should also be noted that control systems such as the EMB actuator are subject to operating conditions such as phase dependent current distribution during force hold, small-amplitude dithering, electrical noise, and controller dynamics can further influence the instantaneous current distribution and power dissipation. Under these conditions, the instantaneous parametric power dissipation must be evaluated to obtain an accurate estimate of the heat generation within the inverter.
	\subsubsection{Phase specific switching and physical interpretation of parameters}
	The current flowing through a given phase is shared between the high-side and low-side MOSFETs according to the instantaneous switching state and duty cycle of that phase. Depending on the sign of the phase current and the PWM state, current is shared between the high-side and low-side devices through channel conduction and, during commutation or dead-time intervals, through diode or reverse conduction paths. In this work, the measured duty cycle is used as an effective weighting factor to partition phase current dependent losses between the high-side and low-side MOSFETs. To represent this behavior in a compact form, the absolute value of the phase current and the measured duty cycle, scaled between 0 and 1, are used to parameterize the power dissipation. The resulting formulation can be viewed as a physics informed surrogate power dissipation model. Rather than attempting to reproduce the detailed semiconductor switching physics, the model captures the dominant loss mechanisms using a compact set of physically motivated terms that can be calibrated directly from experimental data. The instantaneous power dissipation for the high-side and low-side MOSFETs in phase $x$ is expressed as,
	\begin{align}
		P_{HS,x} (t) = \beta_1 I^2 _x (t) D_x (t) + \beta_2 |I_x (t)| f_{sw} D_x (t) + \beta_3 f_{sw}, \\
		P_{LS,x} (t) = \beta_1 I^2 _x (t) (1 - D_x (t)) + \beta_2 |I_x (t)| f_{sw} (1 - D_x (t)) + \beta_3 f_{sw},
	\end{align}
	where the first term represents conduction losses, with $\beta_1$​ acting as an approximation of $R_{\mathrm{DS(on)}}$​. The second term represents switching losses, where $\beta_2 \approx \frac{1}{2} V_{DS} (t_r + t_f),$​ captures the dominant linear contribution of switching-related heat generation. The third term represents losses associated with charging and discharging the device parasitic capacitances during each PWM cycle, with $\beta_3$​ approximating the contribution of $E_{OSS}$​. 
	It should be noted that $\beta_1$, $\beta_2$, and $\beta_3$ are not intended to represent the corresponding datasheet parameters directly. Instead, they are effective parameters that absorb device level power dissipation behavior, measurement limitations, temperature dependence, and operating condition variability into a compact loss representation suitable for ROM calibration. Consequently, the fitted parameters should be interpreted as calibration coefficients that preserve the dominant thermal behavior of the inverter rather than as direct estimates of the underlying semiconductor properties.
	\subsection{Parameter estimation and temperature prediction}
	The power-loss parameters are estimated simultaneously with the thermal-network parameters used in the ROM. The algorithm reads the training datasets and the optimizer estimates both the power-loss parameters and thermal-network parameters by minimizing the sum of squared errors between the measured temperatures and the temperatures predicted by the model. This is performed as a single-shot parameter estimation process in which all unknown parameters are estimated simultaneously. Since all the MOSFETs are of the same component type and all thermocouples and thermistors are of the same sensor type, the corresponding thermal capacitances are expected to be similar. Therefore, the thermal time constants associated with similar components are shared during parameter estimation. However, the thermal resistances are not shared, since doing so would not be physically meaningful. Thermal resistances vary spatially within the system and are therefore estimated independently for each measurement location. This reduces the overall number of unknown parameters while preserving the ability of the model to capture spatial variations in the thermal response. A summary of the solver configurations used for computations is presented in Table \ref{table:solver_summary}
	\begin{table}[h!] 
		\centering 
		\begin{tabular}{|c|c|} \hline Component & Version / Setting \\ \hline Python Version & 3.12 \\ \hline Optimizer & SciPy \texttt{least\_squares()} \\ \hline Least-squares algorithm & Trust-Region Reflective (TRF) \\ \hline Parameter estimation & Ensemble parameter estimation (full rank) \\ \hline Training datasets & Three transient datasets representing dominant Phases U, V, and W \\ \hline Unknown parameters & $\beta_1,\beta_2,\beta_3,R_{ij},K_{ij}$ \\ \hline Bounds - $\beta_1$ & $0.1 \le \beta_1 \le 50$ \\ \hline Bounds - $\beta_2$ & $10^{-2} \le \beta_2 \le 100$ \\ \hline Bounds - $\beta_3$ & $10^{-2} \le \beta_3 \le 100$ \\ \hline Bounds - $R_{ij}, K_{ij}$ & $-15 \le \theta \le 5$ (log space) \\ \hline Initialization & $\beta_i=1.0$, $R_{ij},K_{ij}=-1.0$ \\ \hline Regularization & L2 penalty on $\beta_i, R_{ij}, K_{ij}$ \\ \hline Acceleration & Numba JIT compilation \\ \hline Sampling interval & $1~ms$ \\ \hline Switching frequency & $20~kHz$ \\ \hline \end{tabular}
		\caption{Solver configuration used in LPLSP parameter estimation algorithm.} 
		\label{table:solver_summary} 
		\end{table}
	\section{Results} \label{section:results}
\begin{figure}[htbp]
		\centering
		\includegraphics[width=\linewidth]{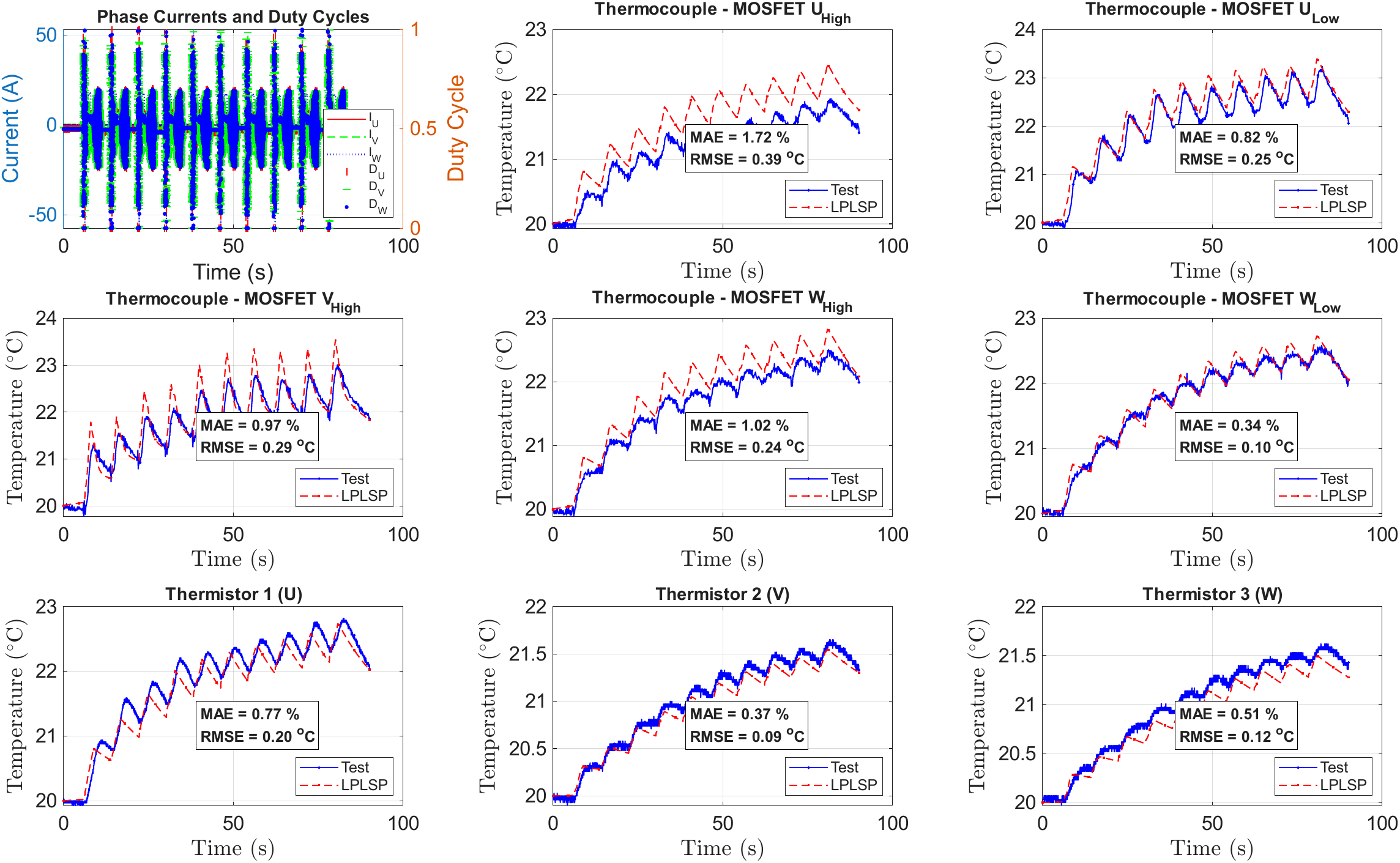}
		\caption{Comparison of temperatures obtained from test and the LPLSP model for a brake force of $25 kN$, applied for $5 s$ and dwell period $5 s$ for 10 repetitions.}
		\label{fig:25kN}
	\end{figure}

\begin{figure}[htbp]
		\centering
		\includegraphics[width=\linewidth]{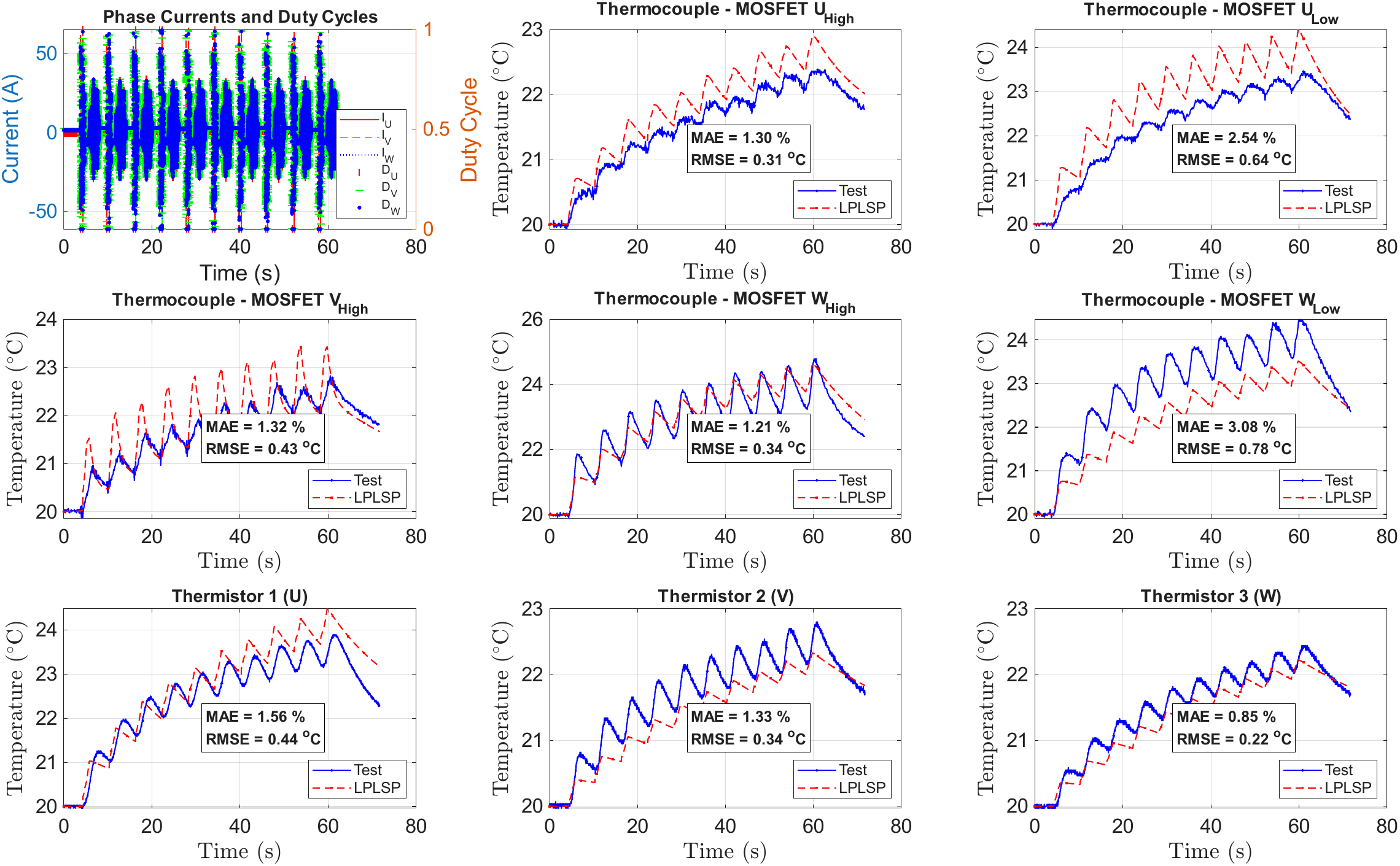}
		\caption{Comparison of temperatures obtained from test and the LPLSP model for a brake force of $45 kN$, applied for $3 s$ and dwell period $3 s$ for 10 repetitions.}
		\label{fig:40kN}
	\end{figure}

\begin{figure}[htbp]
		\centering
		\includegraphics[width=\linewidth]{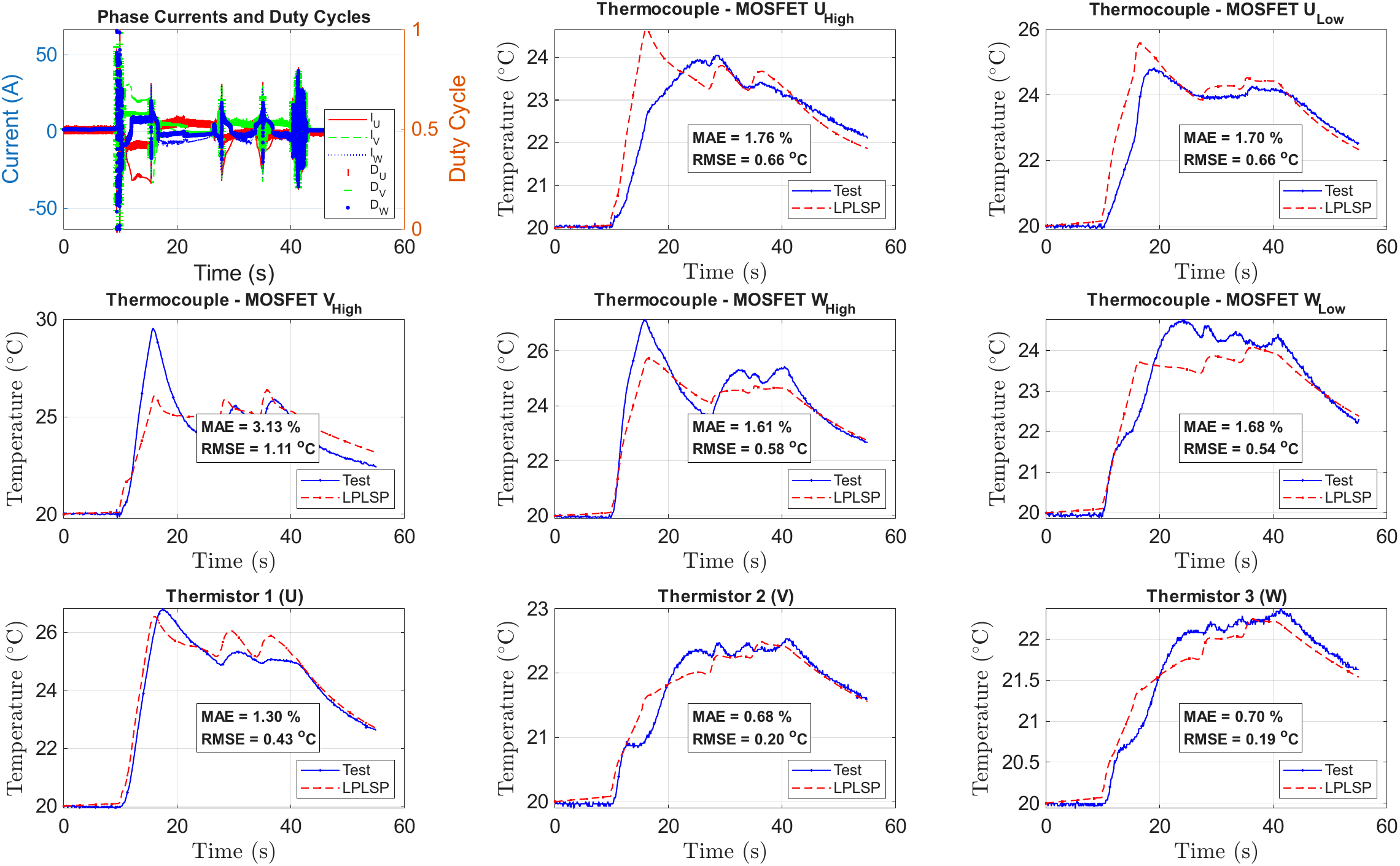}
		\caption{Comparison of temperatures obtained from test and the LPLSP model for a brake force of $50 kN$, applied for $30 s$ and dwell period $15 s$ for 1 repetition.}
		\label{fig:50kN}
	\end{figure}

\begin{figure}[htbp]
		\centering
		\includegraphics[width=\linewidth]{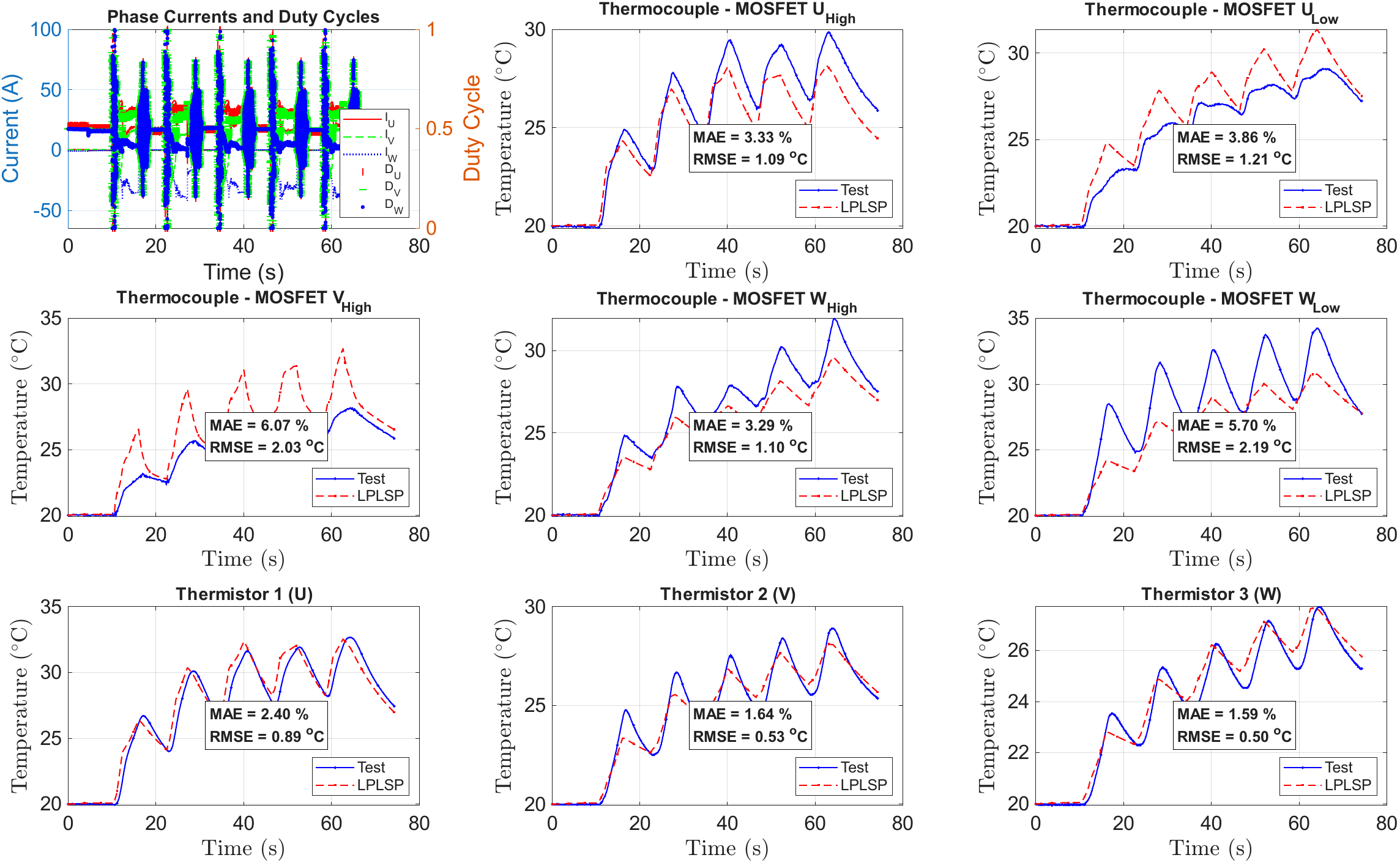}
		\caption{Comparison of temperatures obtained from test and the LPLSP model for a brake force of $65 kN$, applied for $7 s$ and dwell period $5 s$ for 5 repetitions.}
		\label{fig:65kN}
	\end{figure}

\begin{figure}[htbp]
		\centering
		\includegraphics[width=\linewidth]{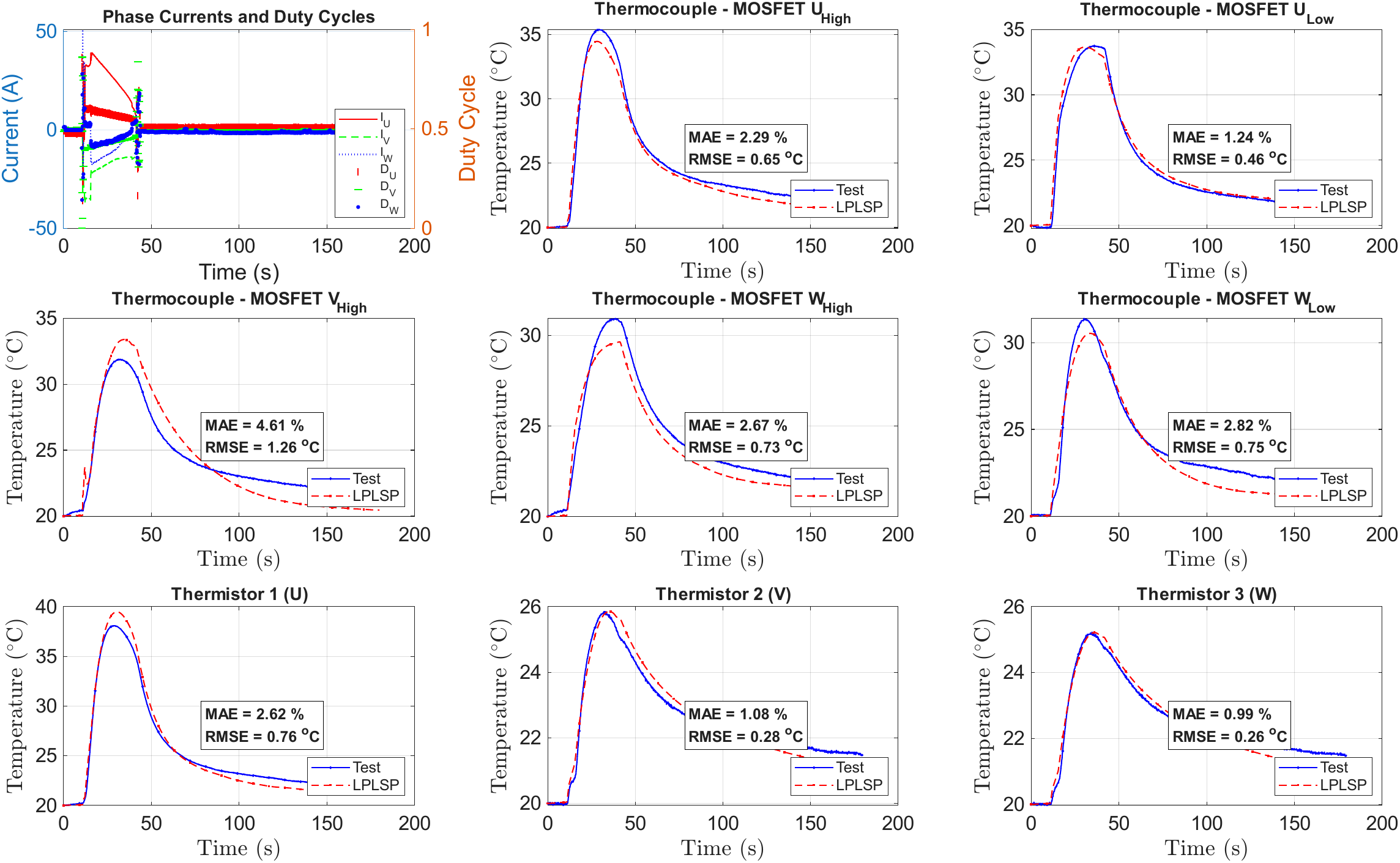}
		\caption{Comparison of temperatures obtained from test and the LPLSP model for a brake force of $75 kN$, applied for $30 s$ and dwell period $140 s$ for 1 repetition.}
		\label{fig:75kN}
	\end{figure}

\begin{figure}[htbp]
		\centering
		\includegraphics[width=\linewidth]{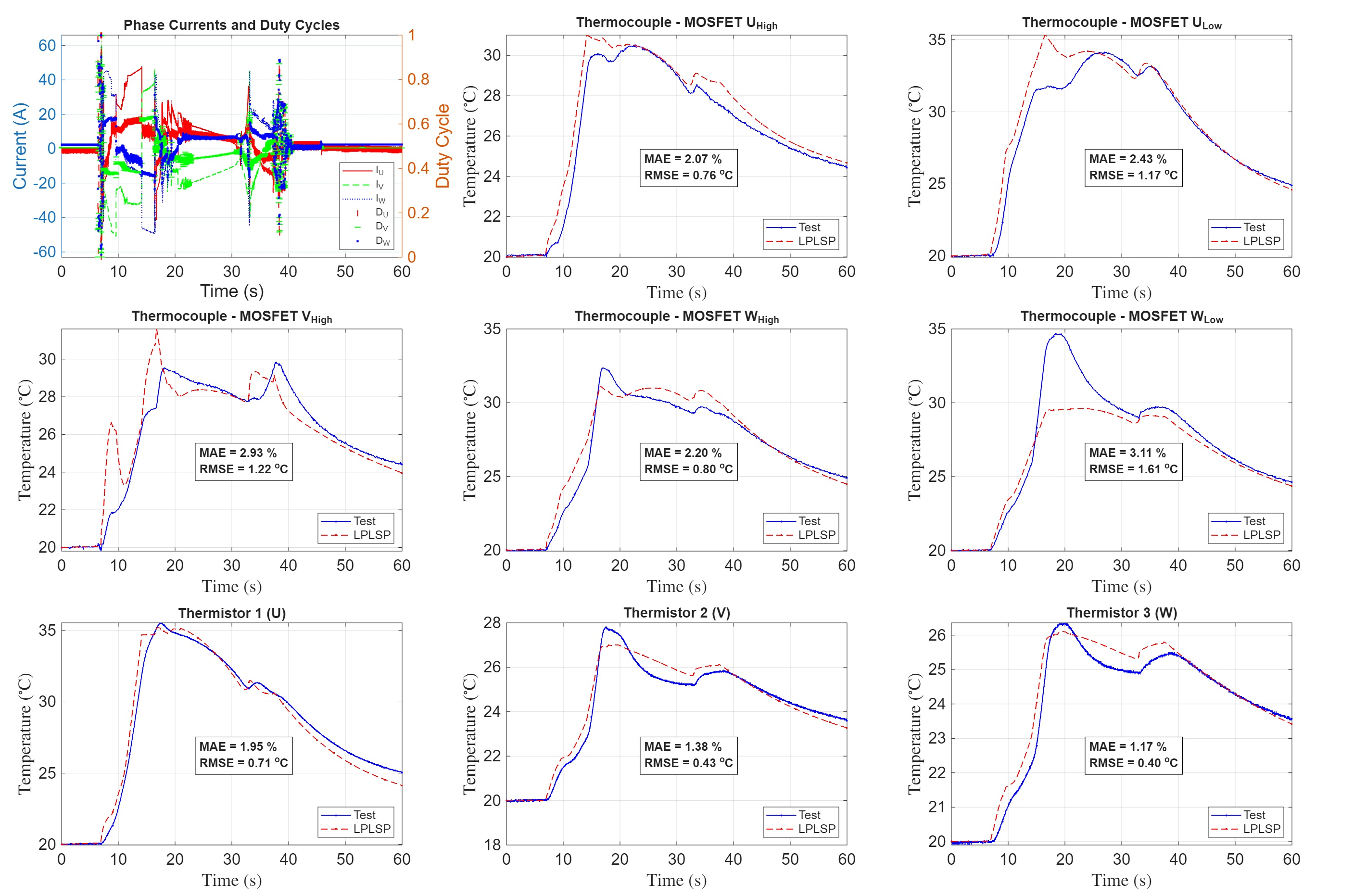}
		\caption{Comparison of temperatures obtained from test and the LPLSP model for a brake force of $85 kN$, applied for $30 s$ and dwell period $20 s$ for 10 repetitions.}
		\label{fig:85kN}
	\end{figure}

	The temperatures predicted by the LPLSP model are compared against measurements from the test setup and are presented in Figs. \ref{fig:25kN}--\ref{fig:85kN}. Data from only five thermocouples are included because the thermocouple mounted on the Phase V low-side MOSFET malfunctioned during testing and was therefore excluded from the analysis. The validation tests were conducted using force requests ranging from $25 kN$ to $85 kN$. For each force level, different duty profiles were applied, including variations in force apply duration, dwell period, and number of repetitions. Together, these tests cover a broad range of operating conditions, including long duration thermal loading, repeated short duration pulses, and repeated medium duration pulses. \\
	Overall, the comparison between the thermocouple measurements, thermistor measurements, and the LPLSP model predictions is very good across the entire range of test conditions. The mean absolute percentage error ($MAE = |T_i - T^m_i| / |T_i|$, where $T_i$ is the thermocouple signal, $T^m_i$ the model prediction) for the thermocouple temperatures ranges from $0.34\%$ to $6.07\%$ in the worst case, with most test conditions exhibiting errors below $3\%$. Similarly, the root mean square error ($RMSE$) remains below $1^\circ C$ for nearly all test cases, reaching a maximum value of $2.19^\circ C$ in the worst-case scenario. The largest error was observed during the $65 kN$ test shown in Fig. \ref{fig:65kN}. Even in this case, the model captures the overall temperature trend and moving average behavior very well. The primary discrepancy is observed in the cycle to cycle variations in the peak temperatures, where the modeled peaks are occasionally slightly higher or lower than the measured values depending on the sensor location. This behavior is consistent with the motor position dependent phase heating characteristics discussed previously. The phase current analysis for this test indicates a non-uniform distribution with Phase U accounting for 37.1 \%, Phase V for 17.7 \% and Phase W for 45.2 \% of the operating time. Consequently, the measured thermocouple temperatures are influenced more strongly by the thermal responses of Phases U and W, than Phase V. However, the ROM parameters are estimated using training datasets representing all three phases and therefore capture the average thermal behavior across multiple phase-locking conditions. As a result, small deviations in the peak temperatures of individual MOSFETs are expected, while the overall thermal trend is accurately predicted. Despite these variations, the maximum error remains below $6\%$, which is generally considered acceptable for reduced-order thermal models of experimental systems. \\
	The thermistor predictions exhibit even better agreement with the measured data. The mean absolute error across all thermistor locations remains below $2.62\%$, while the maximum RMSE is less than $0.89^\circ C$. The modeled temperatures closely follow the measured responses throughout the tests. Compared to the thermocouple locations, the thermistor locations exhibit less sensitivity to phase dependent heating because the sensors are mounted on the PCB rather than directly on the MOSFET packages. As a result, there is influence of a larger thermal mass causing greater spatial averaging, leading to a more consistent thermal response and increased prediction accuracy. \\
	In addition to its accuracy, the proposed methodology is computationally efficient. The total time required to develop the ROM is on the order of $10^1 s$, specifically $37.06 s$ on a computer equipped with an Intel Ultra 7, 265H processor operating at 2.60 GHz and 64 GB of RAM. Computational time along with the maximum error for each test case is presented in Table \ref{table:summary}. As a result, an accurate thermal model of a physical test system can be generated within a very short period of time. Once developed, the ROM can be used to rapidly predict temperatures for previously unseen forces, duty cycles, and ambient temperatures without requiring additional experimental testing.

	\begin{table}[] 
		\centering
		\begin{tabular}{|c|cc|cc|cc|}
			\hline
			\multirow{2}{*}{\begin{tabular}[c]{@{}c@{}}Applied Force \\ ($kN$)\end{tabular}} & \multicolumn{2}{c|}{\begin{tabular}[c]{@{}c@{}}Model Error (max)\\ Thermocouple\end{tabular}}                                             & \multicolumn{2}{c|}{\begin{tabular}[c]{@{}c@{}}Model Error (max)\\ Thermistor\end{tabular}}                                               & \multicolumn{2}{c|}{Computation Time}                                                                                                                   \\ \cline{2-7} 
			& \multicolumn{1}{c|}{\begin{tabular}[c]{@{}c@{}}MAE\\ ($\%$)\end{tabular}} & \begin{tabular}[c]{@{}c@{}}RMSE\\ ($^{\circ} C$)\end{tabular} & \multicolumn{1}{c|}{\begin{tabular}[c]{@{}c@{}}MAE\\ ($\%$)\end{tabular}} & \begin{tabular}[c]{@{}c@{}}RMSE\\ ($^{\circ} C$)\end{tabular} & \multicolumn{1}{c|}{\begin{tabular}[c]{@{}c@{}}Model Build Time\\ ($s$)\end{tabular}} & \begin{tabular}[c]{@{}c@{}}Prediction Time\\ ($s$)\end{tabular} \\ \hline
			25                                                                               & \multicolumn{1}{c|}{1.72}                                                 & 0.39                                                          & \multicolumn{1}{c|}{0.77}                                                 & 0.20                                                          & \multicolumn{1}{c|}{\multirow{6}{*}{37.06}}                                           & 6.54                                                            \\ \cline{1-5} \cline{7-7} 
			40                                                                               & \multicolumn{1}{c|}{3.08}                                                 & 0.78                                                          & \multicolumn{1}{c|}{1.56}                                                 & 0.44                                                          & \multicolumn{1}{c|}{}                                                                 & 5.63                                                            \\ \cline{1-5} \cline{7-7} 
			50                                                                               & \multicolumn{1}{c|}{3.13}                                                 & 1.11                                                          & \multicolumn{1}{c|}{1.30}                                                 & 0.43                                                          & \multicolumn{1}{c|}{}                                                                 & 4.24                                                            \\ \cline{1-5} \cline{7-7} 
			65                                                                               & \multicolumn{1}{c|}{6.07}                                                 & 2.19                                                          & \multicolumn{1}{c|}{2.40}                                                 & 0.89                                                          & \multicolumn{1}{c|}{}                                                                 & 5.36                                                            \\ \cline{1-5} \cline{7-7} 
			75                                                                               & \multicolumn{1}{c|}{4.61}                                                 & 1.26                                                          & \multicolumn{1}{c|}{2.62}                                                 & 0.76                                                          & \multicolumn{1}{c|}{}                                                                 & 0.59                                                            \\ \cline{1-5} \cline{7-7} 
			85                                                                               & \multicolumn{1}{c|}{3.11}                                                 & 1.61                                                          & \multicolumn{1}{c|}{1.95}                                                 & 0.71                                                          & \multicolumn{1}{c|}{}                                                                 & 1.84                                                            \\ \hline
		\end{tabular} 
		\caption{Measured mean absolute percentage error, root mean square error and computation time for model building and prediction for all the validation test cases.}
		\label{table:summary}
	\end{table}
	\section{Conclusion} \label{section:conclusion}
	This work presents a physics-informed reduced-order thermal model based on the Lumped Parameter Linear Superposition (LPLSP) framework developed for an inverter module of electronic control unit of an electromechanical brake actuator and validated using transient experimental measurements. Unlike previous implementations of the LPLSP methodology that were developed primarily using simulation-derived data, the present work extended the framework to a physical test system containing several practical nonlinearities, including switching-induced power fluctuations, sensor noise, motor-position dependent phase heating, and actuator position dithering. The proposed model demonstrated good agreement with measured thermocouple and thermistor temperatures across a wide range of force requests and operating profiles, with most test cases exhibiting errors below 3\% and the worst-case error remaining below 6.1 \%. In addition to its accuracy, the methodology required only a short duration of experimental data for training and generated a complete ROM within approximately 37 s. The results demonstrate that accurate and computationally efficient thermal models can be developed directly from experimental systems, providing a practical tool for reliability assessment, life-cycle studies, and accelerated product development of power electronic systems.
	
	\FloatBarrier
	
	\printbibliography

@INPROCEEDINGS{IEEE_neel,
	author={Padmanabhan, Neelakantan},
	booktitle={SoutheastCon 2024}, 
	title={A Transient Thermal Model for Power Electronics Systems}, 
	year={2024},
	volume={},
	number={},
	pages={1294-1299},
	doi={10.1109/SoutheastCon52093.2024.10500091}}

@inproceedings{SAE1_neel,
	author = {Padmanabhan, Neelakantan},
	title = {A Scalable Approach for Transient Thermal Modeling of Automotive
	Power Electronics},
	booktitle = {Automotive Technical Papers},
	publisher = {SAE International},
	month = {nov},
	year = {2025},
	doi = {https://doi.org/10.4271/2025-01-5073},
	issn = {0148-7191}}

@inproceedings{SAE2_neel,
	author = {Padmanabhan, Neelakantan},
	title = {Rapid Modeling of Transient Thermal Systems through Ensemble Parameter Estimation Applied to the Lumped Parameter Linear Superposition Method},
	booktitle = {Automotive Technical Papers},
	publisher = {SAE International},
	month = {may},
	year = {2026},
	doi = {https://doi.org/10.4271/2026-01-5034},
	issn = {0148-7191}}

@Article{ROM_exp1,
	AUTHOR = {Kang, Seung-Hoon and Choi, Dae-Kyung and Son, Sung-Man and Choi, Choengryul},
	TITLE = {Generation and Validation of CFD-Based ROMs for Real-Time Temperature Control in the Main Control Room of Nuclear Power Plants},
	JOURNAL = {Energies},
	VOLUME = {17},
	YEAR = {2024},
	NUMBER = {24},
	ARTICLE-NUMBER = {6406},
	URL = {https://www.mdpi.com/1996-1073/17/24/6406},
	ISSN = {1996-1073},
	DOI = {10.3390/en17246406}
}

@article{ROM_exp2,
	title={A reduced order model of the thermal profile of the rolls for the real-time control system},
	author={Svyetlichnyy, Dmytro},
	journal={Energies},
	volume={18},
	number={15},
	pages={4005},
	year={2025},
	publisher={MDPI}
}

@article{ROM_exp3,
	title={Physics-informed proper orthogonal decomposition for accurate and superfast prediction of thermal field},
	author={Xiang, Linyi and Zhang, Bisheng and Zha, Yuntao and Xing, Guanying and Yang, Xuan and Wang, Zhaochen and Cheng, Yanhua and Yu, Xingjian and Hu, Run and Luo, Xiaobing},
	journal={ASME Journal of Heat and Mass Transfer},
	volume={147},
	number={7},
	pages={073301},
	year={2025},
	publisher={American Society of Mechanical Engineers}
}

@article{ROM_exp4,
	title={A reduced-order model for whole-chip thermal analysis of microfluidic lab-on-a-chip systems},
	author={Wang, Yi and Song, Hongjun and Pant, Kapil},
	journal={Microfluidics and nanofluidics},
	volume={16},
	number={1},
	pages={369--380},
	year={2014},
	publisher={Springer}
}

@article{ROM_exp5,
	title={A 1D reduced-order model (ROM) for a novel latent thermal energy storage system},
	author={Kailkhura, Gargi and Mandel, Raphael Kahat and Shooshtari, Amir and Ohadi, Michael},
	journal={Energies},
	volume={15},
	number={14},
	pages={5124},
	year={2022},
	publisher={MDPI}
}

@inproceedings{ROM_exp6,
	title={Advanced Thermal Model Correlation Using Reduced-Order Models},
	author={Hengeveld, Derek and Moulton, Jacob},
	year={2021},
	organization={50th International Conference on Environmental Systems}
}

@article{CTN1,
	title={Power Semiconductor Junction Temperature and Lifetime Estimations: A Review},
	author={Morel, Cristina and Morel, Jean-Yves},
	journal={Energies},
	volume={17},
	number={18},
	pages={4589},
	year={2024},
	publisher={MDPI}
}

@article{CTN2,
	title = {Behavioral electrothermal modeling of MOSFET for energy conversion circuits simulation using MATLAB/Simulink},
	journal = {Microelectronics Reliability},
	volume = {154},
	pages = {115340},
	year = {2024},
	issn = {0026-2714},
	doi = {https://doi.org/10.1016/j.microrel.2024.115340},
	url = {https://www.sciencedirect.com/science/article/pii/S0026271424000209},
	author = {Mohamed Baghdadi and Elmostafa Elwarraki and Imane {Ait Ayad} and Naoual Mijlad},
}

@ARTICLE{CTN3,
	author={Xiang, Ziting and Yang, Xin and Wu, Peixin and Zhang, Zhihe and Zhang, Ming},
	journal={IEEE Journal of Emerging and Selected Topics in Power Electronics}, 
	title={Improved Cauer Thermal Network Model Considering Lateral Boundary Heat Flux}, 
	year={2026},
	volume={14},
	number={3},
	pages={3197-3205},
	doi={10.1109/JESTPE.2025.3637205}}

@article{krylov1,
	title={Theory of Krylov subspace methods based on the Arnoldi process with inexact inner products},
	author={Su, Meng and Wen, Chun and Shen, Zhao-Li and Serra-Capizzano, Stefano},
	journal={NHM},
	volume={20},
	number={1},
	pages={15--34},
	year={2025}
}

@article{krylov2,
	author  = {Stoikos, Pavlos and Garyfallou, Dimitrios and Floros, George and Evmorfopoulos, Nestor and Stamoulis, George},
	title   = {The extended and asymmetric extended krylov subspace in moment-matching-based order reduction of large circuit models},
	journal = {arXiv},
	year    = {2022},
	eprint  = {2204.02467},
	url     = {https://arxiv.org/abs/2204.02467}
}

@article{krylov3,
	title={Practical issues of model order reduction with Krylov-subspace methods},
	author={Heres, PJ and Schilders, WHA},
	year={2004},
	publisher={Technische Universiteit Eindhoven}
}

@phdthesis{krylov4,
	title={Krylov subspace techniques for model reduction and the solution of linear matrix equations},
	author={Ahmad, Mian Ilyas},
	year={2011},
	school={Imperial College London}
}

@article{BT1,
	title={Balanced truncation model reduction for linear time-varying systems},
	author={Lang, Norman and Saak, Jens and Stykel, Tatjana},
	journal={Mathematical and computer modelling of dynamical systems},
	volume={22},
	number={4},
	pages={267--281},
	year={2016},
	publisher={Taylor \& Francis}
}

@article{POD1,
	title={A proper orthogonal decomposition analysis method for transient nonlinear heat conduction problems. Part 1: Basic algorithm},
	author={Zhu, Qiang-Hua and Liang, Yu and Gao, Xiao-Wei},
	journal={Numerical Heat Transfer, Part B: Fundamentals},
	volume={77},
	number={2},
	pages={87--115},
	year={2020},
	publisher={Taylor \& Francis}
}

@article{POD2,
	title={The proper orthogonal decomposition in the analysis of turbulent flows},
	author={Berkooz, Gal and Holmes, Philip and Lumley, John L},
	journal={Annual review of fluid mechanics},
	volume={25},
	number={1},
	pages={539--575},
	year={1993},
	publisher={Annual Reviews 4139 El Camino Way, PO Box 10139, Palo Alto, CA 94303-0139, USA}
}

@article{POD3,
	title={A proper orthogonal decomposition based system-level thermal modeling methodology for shipboard power electronics cabinets},
	author={Haider, Syed I and Burton, Ludovic and Joshi, Yogendra},
	journal={Heat transfer engineering},
	volume={29},
	number={2},
	pages={198--215},
	year={2008},
	publisher={Taylor \& Francis}
}

@article{POD4,
	author  = {Padmanabhan, Neelakantan},
	title   = {Reduced order model of a convection-diffusion equation using Proper Orthogonal Decomposition},
	journal = {arXiv},
	year    = {2023},
	eprint  = {2303.07176},
	url     = {https://arxiv.org/abs/2303.07176}
}

@Article{PINN1,
	AUTHOR = {Xing, Zebin and Cheng, Heng and Cheng, Jing},
	TITLE = {Deep Learning Method Based on Physics-Informed Neural Network for 3D Anisotropic Steady-State Heat Conduction Problems},
	JOURNAL = {Mathematics},
	VOLUME = {11},
	YEAR = {2023},
	NUMBER = {19},
	ARTICLE-NUMBER = {4049},
	URL = {https://www.mdpi.com/2227-7390/11/19/4049},
	ISSN = {2227-7390},
	DOI = {10.3390/math11194049}
}

@article{PINN2,
	title = {SOLVING MULTI-MEDIA NONLINEAR TRANSIENT HEAT CONDUCTION PROBLEM BASED ON PHYSICS-INFORMED NEURAL NETWORKS},
	journal = {Chinese Journal of Theoretical and Applied Mechanics},
	volume = {57},
	number = {1},
	pages = {89-102},
	year = {2025},
	issn = {0459-1879},
	doi = {10.6052/0459-1879-24-337},
	url = {/article/id/67079d21ca140b7cb93630da},
	author = {Chen Haolong and Tang Xinyue and Wang Runhua and Zhou Huanlin and Liu Zhanli}
}

@Article{PINN3,
	AUTHOR = {Du, Zichen and Lu, Renhao},
	TITLE = {Physics-Informed Neural Networks for Advanced Thermal Management in Electronics and Battery Systems: A Review of Recent Developments and Future Prospects},
	JOURNAL = {Batteries},
	VOLUME = {11},
	YEAR = {2025},
	NUMBER = {6},
	ARTICLE-NUMBER = {204},
	URL = {https://www.mdpi.com/2313-0105/11/6/204},
	ISSN = {2313-0105},
	DOI = {10.3390/batteries11060204}
}

@article{PINN4,
	title={Learning to PINN Down PDEs: Lessons from Developing a Physics-Informed Neural Network Framework},
	author={Padmanabhan, Neelakantan},
	journal={Authorea Preprints},
	year={2025},
	publisher={Authorea}
}

@article{OPIN1,
	title={Learning nonlinear reduced models from data with operator inference},
	author={Kramer, Boris and Peherstorfer, Benjamin and Willcox, Karen E},
	journal={Annual Review of Fluid Mechanics},
	volume={56},
	number={1},
	pages={521--548},
	year={2024},
	publisher={Annual Reviews}
}

@inproceedings{OPIN2,
	title={Operator Inference-Based Model Order Reduction of Thermal Protection System Finite Element Simulations},
	author={Blonigan, Patrick J and Tencer, John and Babiniec, Sean and Murray, Jonathan},
	booktitle={AIAA SCITECH 2025 Forum},
	pages={2133},
	year={2025}
}

@article{OPIN3,
	title={Operator inference for non-intrusive model reduction of systems with non-polynomial nonlinear terms},
	author={Benner, Peter and Goyal, Pawan and Kramer, Boris and Peherstorfer, Benjamin and Willcox, Karen},
	journal={Computer Methods in Applied Mechanics and Engineering},
	volume={372},
	pages={113433},
	year={2020},
	publisher={Elsevier}
}

@article{WFest,
	title={Direct estimation of parameters in ODE models using WENDy: Weak-form estimation of nonlinear dynamics},
	author={Bortz, David M and Messenger, Daniel A and Dukic, Vanja},
	journal={Bulletin of Mathematical Biology},
	volume={85},
	number={11},
	pages={110},
	year={2023},
	publisher={Springer}
}

@article{ClassicID1,
	title = {Identification of the main thermal characteristics of building components using MATLAB},
	journal = {Building and Environment},
	volume = {43},
	number = {2},
	pages = {170-180},
	year = {2008},
	note = {Outdoor Testing, Analysis and Modelling of Building Components},
	issn = {0360-1323},
	doi = {https://doi.org/10.1016/j.buildenv.2006.10.030},
	url = {https://www.sciencedirect.com/science/article/pii/S0360132306002976},
	author = {M.J. Jiménez and H. Madsen and K.K. Andersen}
}

@misc{ClassicID2,
	title = {Comparison of Various Model Identification Methods},
	howpublished = {\url{https://www.mathworks.com/help/ident/ug/comparison-of-various-model-identification-methods.html}},
	note = {Accessed: 2026-04-09}
}

@article{LPTN1,
	title={Lumped Parameter Thermal Network for Automotive Components: Modeling, Simulation, System Identification, and Parameter Estimation},
	author={Kehe, Maximilian and Enke, Wolfram and Rottengruber, Hermann},
	journal={Automotive Technical Papers 369401},
	year={2025}
}

@article{LPTN2,
	title={Lumped-parameters thermal network of PM synchronous machines for automotive brake-by-wire systems},
	author={Graffeo, Federica and Vaschetto, Silvio and Miotto, Alessio and Carbone, Fabio and Tenconi, Alberto and Cavagnino, Andrea},
	journal={Energies},
	volume={14},
	number={18},
	pages={5652},
	year={2021},
	publisher={MDPI}
}

@software{neel_github,
	author       = {Padmanabhan, Neelakantan},
	title        = {Lumped Parameter Linear Superposition (LPLSP)},
	month        = jul,
	year         = 2026,
	publisher    = {Zenodo},
	version      = {v1.0.0},
	doi          = {10.5281/zenodo.21285332},
	url          = {https://doi.org/10.5281/zenodo.21285332},
}

\end{document}